\documentclass[letterpaper,11pt]{article}

\usepackage{amsmath,amssymb,amstext,mathrsfs}
\usepackage{slashed}
\usepackage{array}

\usepackage{graphicx}
\usepackage{xcolor}

\usepackage{cite}

\usepackage[colorlinks=true,linkcolor=blue,citecolor=blue,urlcolor=blue]{hyperref}

\newcommand{\nn}{\nonumber}
\allowdisplaybreaks

\newcommand{\rmi}{{\rm i}}
\newcommand{\hG}{\widehat G}
\newcommand{\hH}{\widehat H}
\newcommand{\hE}{\widehat E}
\newcommand{\hV}{\widehat V}
\newcommand{\hF}{\widehat F}
\newcommand{\hR}{\widehat R}
\newcommand{\hD}{\widehat D}
\newcommand{\hDs}{\widehat{\slashed{D}}}
\newcommand{\hpsi}{\widehat\psi}
\newcommand{\cE}{\mathcal E}
\newcommand{\cY}{\mathcal Y}
\newcommand{\cM}{\mathcal M}
\newcommand{\cL}{\mathcal L}
\newcommand{\cF}{\mathcal F}
\newcommand{\cLW}{\cL_{C^2+\frac16R^2}}

\makeatletter
	\@addtoreset{equation}{section}
	\makeatother

\begin{document}

\begin{titlepage}
	\bigskip
	\begin{center}
		{\LARGE\bfseries The Yang-Mills Map in Five-Dimensional\\[2mm] Gauged Supergravity}
		\\[10mm]
		\textbf{Cagatay Okyay and Mehmet Ozkan}\\[5mm]
		\vskip 25pt

		{\em  \hskip -.1truecm Department of Physics, \.Istanbul Technical University,  \\
			Maslak, 34469, \.Istanbul, T\"urkiye  \vskip 10pt }

		{email: {\tt okyay15@itu.edu.tr, ozkanmehm@itu.edu.tr}}

	\end{center}

	\vspace{3ex}

	\begin{center}
		{\bfseries Abstract}
	\end{center}
	\begin{quotation} \noindent
We extend the map between the Yang-Mills multiplet and the supergravity multiplet to gauged five-dimensional $\mathcal N=2$ supergravity. In the ungauged theory, the spin connection with torsion transforms as the gauge field of a Yang-Mills multiplet whose gauge group is the Lorentz group. We show that this is no longer the case in the gauged theory, and that the map is restored when the gauge group is enlarged to the supergroup $SU(2,2|1)$. The fields of the gauged dilaton Weyl multiplet and of the linear multiplet then form a Yang-Mills multiplet of $SU(2,2|1)$, off-shell and to all orders in the fermions. Any supersymmetric action for the Yang-Mills multiplet in this background therefore gives rise to an invariant of gauged supergravity that is built from the Riemann tensor itself. As a first application, we use the Yang-Mills action to obtain the gauged Riemann squared invariant, which agrees with the known combination of curvature squared invariants. We also couple this invariant to an arbitrary number of vector multiplets and present its bosonic part explicitly.
	\end{quotation}

	\vfill
	\flushleft{\today}
\end{titlepage}

\tableofcontents

\bigskip

\section{Introduction}
\label{sec:intro}

Higher-derivative corrections to supergravity arise in the low-energy limit of string theory, and in gauged supergravity they are needed for tests of the AdS/CFT correspondence beyond the leading order. In five dimensions, for instance, the four-derivative corrections have been used to study the thermodynamics of AdS$_5$ black holes \cite{Bobev:2021qxx,Bobev:2022bjm,Cassani:2022lrk}. In such applications, one is usually interested in the on-shell theory, and not every higher-derivative term is then relevant. The terms that contain the Ricci tensor or the Ricci scalar can be removed by field redefinitions, up to terms with matter fields and a shift of the two-derivative couplings \cite{Liu:2008kt,Liu:2022sew,Cassani:2022lrk}. What remains are the contractions of the Riemann tensor, or equivalently of the Weyl tensor. At the four-derivative level, the only such term is the Riemann tensor squared. At higher orders, on the other hand, there are several inequivalent contractions. For instance, the Lorentz indices of four Riemann tensors can be contracted in a single trace, ${\rm tr}R^4$, or in a product of two traces, $({\rm tr}R^2)^2$. In order to construct the supersymmetric completion of such terms, one needs a building block that contains the Riemann tensor itself and not only its square.

In five dimensions, there are two different Weyl multiplets on which an off-shell construction can be based \cite{Bergshoeff:2001hc}. In the standard Weyl multiplet, the natural object is the Weyl tensor. Its square appears in the scalar field $N$ of a composite linear multiplet, which leads to the supersymmetric completion of the Weyl tensor squared \cite{Hanaki:2006pj}. This invariant can also be used in gauged supergravity, since the gauging is due to the coupling of a vector multiplet to a linear multiplet or to a hypermultiplet, and it does not modify the Weyl multiplet. However, since $N$ is a scalar, its powers only give rise to powers of the Weyl tensor squared, and it is not clear how to obtain the other contractions from it.

In the dilaton Weyl multiplet, the natural object is the Riemann tensor. As shown in \cite{Bergshoeff:2011xn}, the spin connection with torsion transforms as the gauge field of a Yang-Mills multiplet whose gauge group is the Lorentz group, and the supersymmetric completion of the Riemann tensor squared then follows from the Yang-Mills action. The importance of this map goes beyond this invariant. The field strength of the Yang-Mills multiplet is the Riemann tensor itself, and any supersymmetric action for the Yang-Mills multiplet gives rise to an invariant for supergravity. In particular, the actions with ${\rm tr}F^4$ and $({\rm tr}F^2)^2$ would give rise to the two contractions mentioned above. In ten dimensions, the actions with $({\rm tr}F^2)^2$ and $({\rm tr}R^2)^2$ are indeed related in this way \cite{deRoo:1992zp}. The construction of such Yang-Mills actions is still a challenge, but it is a simpler problem than a direct construction in supergravity.

So far, this map was only known in ungauged supergravity. In contrast to the standard Weyl multiplet, the dilaton Weyl multiplet is modified by the gauging \cite{Coomans:2012cf}, and the spin connection with torsion no longer transforms as a gauge field of the Lorentz group. For this reason, it was stated in \cite{Gold:2023ymc} that the construction of the Riemann squared invariant cannot be extended to the gauged theory. The invariant itself was later obtained as a linear combination of two other invariants \cite{Gold:2025ttt}. However, this does not provide the underlying Yang-Mills multiplet, which is the building block that is needed at higher orders.

The purpose of this paper is to fill this gap. We show that the map can be extended to gauged supergravity if the Yang-Mills gauge group is taken to be the supergroup $SU(2,2|1)$ instead of the Lorentz group. The reason is that the anticommutator of two supersymmetry generators contains the Lorentz generators in the anti-de Sitter superalgebra, so that the gravitino must be treated as one of the Yang-Mills gauge fields. The map holds off-shell and to all orders in the fermions. As a first application, we obtain the gauged Riemann squared invariant from the Yang-Mills action. We then couple this invariant to $n$ vector multiplets and give its bosonic part, which extends the result of \cite{Ozkan:2013nwa} for the ungauged theory. Such couplings are needed for black holes with multiple electric charges \cite{Cassani:2023vsa,Cassani:2024tvk}. The construction of quartic Yang-Mills actions and the corresponding invariants with four Riemann tensors is in progress \cite{wip}.

This paper is organized as follows. In Section \ref{sec:ungauged}, we review the map in the ungauged theory. In Section \ref{sec:gauged}, we extend it to gauged supergravity. In Section \ref{sec:invariant}, we use the map to construct the gauged Riemann squared invariant and compare it with the literature. In Section \ref{sec:vector}, we couple this invariant to $n$ vector multiplets. We present our conclusions in Section \ref{sec:conclusions}.

\section{The Yang-Mills Map in Five Dimensions}
\label{sec:ungauged}

In this section, we review the map between the Yang-Mills multiplet and the supergravity multiplet in five dimensions \cite{Bergshoeff:2011xn}. The map is based on an observation that was first made in six and ten dimensions \cite{Bergshoeff:1986vy,Bergshoeff:1986wc,Bergshoeff:1987rb,Bergshoeff:1989de} and that was later used in three \cite{Andringa:2009yc,Alkac:2014hwa} and four dimensions \cite{Mishra:2020jlc}. When a suitable bosonic torsion is added to the spin connection, it transforms under supersymmetry as the gauge field of a Yang-Mills multiplet whose gauge group is the Lorentz group, with the gravitino curvature playing the role of the gaugino. Since an action for the Yang-Mills multiplet is much easier to construct than a higher-derivative action for supergravity, this observation provides an efficient way to obtain the supersymmetric completion of the Riemann tensor squared. We will refer to it as the Yang-Mills map.

Here, we are only interested in the map itself. We first present the supergravity multiplet and the Yang-Mills multiplet in its background, and then we compare their transformation rules. Since the two sets of rules must agree to all orders in the fermions, we give them in their complete form. Our conventions are those of \cite{Aksoy:2026tmp}. In particular, the $SU(2)$ indices are raised and lowered according to $X^i=\varepsilon^{ij}X_j$ and $X_i=X^j\varepsilon_{ji}$, and we write $\bar\lambda\chi=\bar\lambda^i\chi_i$ when they are suppressed.

The off-shell $D=5$, $\mathcal N=2$ supergravity multiplet consists of the fields
\begin{equation}
\left(e_\mu{}^a,\ \psi_\mu^i,\ C_\mu,\ B_{\mu\nu},\ V_\mu{}^{ij}\right),
\label{eq:sugra}
\end{equation}
which are the vielbein, a symplectic Majorana gravitino, a vector field, an antisymmetric tensor gauge field and the gauge field $V_\mu{}^{ij}=V_\mu{}^{ji}$ of the $SU(2)$ R-symmetry. These fields have $(10,32,4,6,12)$ off-shell degrees of freedom. The multiplet follows from the dilaton Weyl multiplet \cite{Bergshoeff:2001hc} upon fixing the dilatations, the special conformal transformations and the $S$-supersymmetry. Its supersymmetry transformation rules are given by \cite{Bergshoeff:2011xn,Ozkan:2013uk}
\begin{align}
\delta e_\mu{}^a={}&\tfrac12\bar\epsilon\gamma^a\psi_\mu\,,\nn\\*
\delta\psi_\mu^i={}&D_\mu(\omega_-)\epsilon^i-\tfrac12\rmi\hG_{\mu\nu}\gamma^\nu\epsilon^i\,,\nn\\*
\delta C_\mu={}&-\tfrac12\rmi\bar\epsilon\psi_\mu\,,\nn\\
\delta B_{\mu\nu}={}&\tfrac12\bar\epsilon\gamma_{[\mu}\psi_{\nu]}+C_{[\mu}\delta C_{\nu]}\,,\nn\\
\delta V_\mu{}^{ij}={}&\tfrac12\bar\epsilon^{(i}\gamma^\nu\hpsi_{\mu\nu}^{j)}-\tfrac16\bar\epsilon^{(i}\gamma\cdot\hH\psi_\mu^{j)}-\tfrac14\rmi\bar\epsilon^{(i}\gamma\cdot\hG\psi_\mu^{j)}\,,
\label{eq:sugrasusy}
\end{align}
where we use the notation $\gamma\cdot\hG=\gamma^{\mu\nu}\hG_{\mu\nu}$ and $\gamma\cdot\hH=\gamma^{\mu\nu\rho}\hH_{\mu\nu\rho}$. The covariant derivative of the supersymmetry parameter is given by
\begin{equation}
D_\mu(\omega)\epsilon^i=\big(\partial_\mu+\tfrac14\omega_\mu{}^{ab}\gamma_{ab}\big)\epsilon^i-V_\mu{}^{ij}\epsilon_j\,,
\label{eq:Deps}
\end{equation}
and the spin connections with bosonic torsion are defined as
\begin{equation}
\omega_{\mu\pm}{}^{ab}=\omega_\mu{}^{ab}\pm\hH_\mu{}^{ab}\,.
\label{eq:omegapm}
\end{equation}
The spin connection $\omega_\mu{}^{ab}$ contains the usual gravitino bilinears and is determined by the condition $2D_{[\mu}(\omega)e_{\nu]}{}^a=\tfrac12\bar\psi_\mu\gamma^a\psi_\nu$. The supercovariant field strengths are given by
\begin{align}
\hG_{\mu\nu}={}&G_{\mu\nu}+\tfrac12\rmi\bar\psi_{[\mu}\psi_{\nu]}\,,\nn\\*
\hH_{\mu\nu\rho}={}&3\partial_{[\mu}B_{\nu\rho]}+\tfrac32C_{[\mu}G_{\nu\rho]}-\tfrac34\bar\psi_{[\mu}\gamma_\nu\psi_{\rho]}\,,\nn\\*
\hpsi_{\mu\nu}^i={}&2D_{[\mu}(\omega_-)\psi_{\nu]}^i-\rmi\hG_{[\mu|\rho|}\gamma^\rho\psi_{\nu]}^i\,,\nn\\*
\hV_{\mu\nu}{}^{ij}={}&V_{\mu\nu}{}^{ij}-\bar\psi_{[\mu}^{(i}\gamma^\rho\hpsi_{\nu]\rho}^{j)}+\tfrac16\bar\psi_{[\mu}^{(i}\gamma\cdot\hH\psi_{\nu]}^{j)}+\tfrac14\rmi\bar\psi_{[\mu}^{(i}\gamma\cdot\hG\psi_{\nu]}^{j)}\,,
\label{eq:hats}
\end{align}
with $G_{\mu\nu}=2\partial_{[\mu}C_{\nu]}$ and $V_{\mu\nu}{}^{ij}=2\partial_{[\mu}V_{\nu]}{}^{ij}-2V_{[\mu}{}^{k(i}V_{\nu]k}{}^{j)}$.

The $D=5$, $\mathcal N=2$ Yang-Mills multiplet has $8+8$ off-shell degrees of freedom for each generator of the gauge group. Denoting the Yang-Mills index by $I$, it consists of the vector fields $A_\mu^I$, the real scalars $\rho^I$, the symplectic Majorana spinors $\lambda^{iI}$ and the $SU(2)$ triplets of auxiliary scalars $Y^{ijI}$. Setting the Yang-Mills coupling constant to one, the transformation rules in the background of the supergravity multiplet (\ref{eq:sugra}) are given by \cite{Bergshoeff:2002qk,Bergshoeff:2011xn}
\begin{align}
\delta A_\mu^I={}&\tfrac12\bar\epsilon\gamma_\mu\lambda^I-\tfrac12\rmi\rho^I\bar\epsilon\psi_\mu\,,\nn\\
\delta\rho^I={}&\tfrac12\rmi\bar\epsilon\lambda^I\,,\nn\\
\delta\lambda^{iI}={}&-\tfrac14\gamma\cdot\hF^I\epsilon^i-\tfrac12\rmi\hDs\rho^I\epsilon^i+\tfrac14\rho^I\gamma\cdot\hG\epsilon^i-Y^{ijI}\epsilon_j\,,\nn\\
\delta Y^{ijI}={}&-\tfrac12\bar\epsilon^{(i}\hDs\lambda^{j)I}-\tfrac1{24}\bar\epsilon^{(i}\gamma\cdot\hH\lambda^{j)I}-\tfrac12\rmi\bar\epsilon^{(i}f_{JK}{}^I\rho^J\lambda^{j)K}\,,
\label{eq:YMsusy}
\end{align}
where the supercovariant field strength and the supercovariant derivatives are defined as
\begin{align}
\hF_{\mu\nu}^I={}&F_{\mu\nu}^I-\bar\psi_{[\mu}\gamma_{\nu]}\lambda^I+\tfrac12\rmi\rho^I\bar\psi_{[\mu}\psi_{\nu]}\,,\nn\\
\hD_\mu\rho^I={}&\partial_\mu\rho^I+f_{JK}{}^IA_\mu^J\rho^K-\tfrac12\rmi\bar\psi_\mu\lambda^I\,,\nn\\
\hD_\mu\lambda^{iI}={}&\big(\partial_\mu+\tfrac14\omega_\mu{}^{ab}\gamma_{ab}\big)\lambda^{iI}-V_\mu{}^{ij}\lambda_j^I+f_{JK}{}^IA_\mu^J\lambda^{iK}\nn\\
&+\tfrac14\big(\gamma\cdot\hF^I-\rho^I\gamma\cdot\hG\big)\psi_\mu^i+\tfrac12\rmi\hDs\rho^I\psi_\mu^i+Y^{ijI}\psi_{\mu j}\,.
\label{eq:YMcov}
\end{align}
Here, $F_{\mu\nu}^I=2\partial_{[\mu}A_{\nu]}^I+f_{JK}{}^IA_\mu^JA_\nu^K$ is the Yang-Mills field strength, and $f_{JK}{}^I$ are the structure constants of the gauge group with generators $T_I$, which satisfy $[T_I,T_J]=f_{IJ}{}^KT_K$. We use $D_\mu\rho^I$ and $D_\mu(\omega)\lambda^{iI}$ to denote the covariant derivatives without the terms that contain the gravitino.

In order to find the map between the two multiplets, we consider the transformation rule of the spin connection with torsion $\omega_{\mu+}{}^{ab}$. Using (\ref{eq:sugrasusy}), we find
\begin{align}
\delta\omega_{\mu+}{}^{ab}={}&-\tfrac12\bar\epsilon\gamma_\mu\hpsi^{ab}-\tfrac12\rmi\hG^{ab}\bar\epsilon\psi_\mu\,,\nn\\
\delta\hG^{ab}={}&-\tfrac12\rmi\bar\epsilon\hpsi^{ab}\,.
\label{eq:domegap}
\end{align}
Comparing with (\ref{eq:YMsusy}), we see that $\omega_{\mu+}{}^{ab}$ transforms as a Yang-Mills gauge field, with $\hG^{ab}$ playing the role of the scalar and $-\hpsi^{iab}$ that of the gaugino. The pair of indices $ab$ labels the adjoint representation of the Lorentz group $SO(4,1)$, which is the Yang-Mills gauge group. Note that this property does not hold for $\omega_{\mu-}{}^{ab}$, which is the connection that appears in the transformation rule of the gravitino.

Next, we consider the transformation rule of the gravitino curvature. The commutator of two covariant derivatives in (\ref{eq:sugrasusy}) gives rise to the curvature of $\omega_{\mu-}{}^{ab}$, whereas the comparison with (\ref{eq:YMsusy}) requires the curvature of $\omega_{\mu+}{}^{ab}$. The two are related by the identity
\begin{equation}
R_{abcd}(\omega_-)=R_{cdab}(\omega_+)-3G_{[ab}G_{cd]}\,,
\label{eq:pairexchange}
\end{equation}
where $R_{\mu\nu}{}^{ab}(\omega)=2\partial_{[\mu}\omega_{\nu]}{}^{ab}+2\omega_{[\mu}{}^{ac}\omega_{\nu]c}{}^b$ and we have suppressed the terms bilinear in the fermions. This identity follows from the Bianchi identity $\partial_{[\mu}H_{\nu\rho\sigma]}=\tfrac34G_{[\mu\nu}G_{\rho\sigma]}$. Upon using it in its supercovariant form, we obtain
\begin{equation}
\delta\hpsi^{iab}=\tfrac14\gamma^{\mu\nu}\hR_{\mu\nu}{}^{ab}(\omega_+)\epsilon^i+\tfrac12\rmi\hDs\hG^{ab}\epsilon^i-\tfrac14\hG^{ab}\gamma\cdot\hG\epsilon^i-\hV^{ijab}\epsilon_j\,,
\label{eq:dpsihat}
\end{equation}
where the supercovariant curvature and derivative follow from (\ref{eq:YMcov}). Together with the supercovariant derivative of $\hpsi^{iab}$, which we need below, they are given by
\begin{align}
\hR_{\mu\nu}{}^{ab}(\omega_+)={}&R_{\mu\nu}{}^{ab}(\omega_+)+\bar\psi_{[\mu}\gamma_{\nu]}\hpsi^{ab}+\tfrac12\rmi\hG^{ab}\bar\psi_{[\mu}\psi_{\nu]}\,,\nn\\
\hD_\mu\hG^{ab}={}&D_\mu(\omega_+)\hG^{ab}+\tfrac12\rmi\bar\psi_\mu\hpsi^{ab}\,,\nn\\
\hD_\mu\hpsi^{iab}={}&D_\mu(\omega,\omega_+)\hpsi^{iab}-\tfrac14\gamma^{\nu\rho}\hR_{\nu\rho}{}^{ab}(\omega_+)\psi_\mu^i-\tfrac12\rmi\hDs\hG^{ab}\psi_\mu^i\nn\\
&+\tfrac14\hG^{ab}\gamma\cdot\hG\psi_\mu^i+\hV^{ijab}\psi_{\mu j}\,.
\label{eq:Rhat}
\end{align}
It is important to note that the indices $ab$ are treated as Yang-Mills indices. They are therefore rotated by $\omega_{\mu+}{}^{ab}$, while the spinor indices are rotated by $\omega_\mu{}^{ab}$, which is indicated by the notation $D_\mu(\omega,\omega_+)$. The transformation rule (\ref{eq:dpsihat}) agrees with that of $\lambda^{iI}$ in (\ref{eq:YMsusy}) if the auxiliary field $Y^{ijI}$ is identified with $-\hV^{ijab}$. As a final step, we therefore consider the $SU(2)$ curvature, for which we find
\begin{equation}
\delta\hV^{ijab}=-\tfrac12\bar\epsilon^{(i}\hDs\hpsi^{j)ab}-\tfrac1{24}\bar\epsilon^{(i}\gamma\cdot\hH\hpsi^{j)ab}-\rmi\hG^{[a}{}_c\,\bar\epsilon^{(i}\hpsi^{j)|c|b]}\,,
\label{eq:dVhat}
\end{equation}
where the supercovariant derivative of $\hpsi^{iab}$ is given in (\ref{eq:Rhat}). This indeed agrees with the transformation rule of $Y^{ijI}$.

Summarizing, the transformation rules of the two multiplets coincide under the identifications
\begin{equation}
\left(A_\mu^I,\ \rho^I,\ \lambda^{iI},\ Y^{ijI}\right)\quad\longleftrightarrow\quad\left(\omega_{\mu+}{}^{ab},\ \hG^{ab},\ -\hpsi^{iab},\ -\hV^{ijab}\right).
\label{eq:map}
\end{equation}
Consequently, any locally supersymmetric action for the Yang-Mills multiplet gives rise to an invariant for the supergravity multiplet. In particular, the kinetic term of the Yang-Mills field becomes the square of the Riemann tensor. This concludes our review of the map in the ungauged theory.

\section{The Yang-Mills Map in Gauged Supergravity}
\label{sec:gauged}

In this section, we extend the map (\ref{eq:map}) to gauged supergravity. We first explain why the map fails in the gauged theory and how this leads us to enlarge the Yang-Mills gauge group from the Lorentz group to the supergroup $SU(2,2|1)$. We then present the gauged supergravity multiplet and the Yang-Mills multiplet of $SU(2,2|1)$, and finally we give the map between the two.

The off-shell formulation of gauged supergravity \cite{Coomans:2012cf} is obtained by coupling the supergravity multiplet (\ref{eq:sugra}) to a linear multiplet, which contains an $SU(2)$ triplet of scalars $L^{ij}$ and a symplectic Majorana spinor $\varphi^i$. In the gauged theory, the transformation rule of the gravitino picks up the term $\tfrac12\rmi gL^{ij}\gamma_\mu\epsilon_j$, where $g$ is the gauge coupling constant, and the field strength of $B_{\mu\nu}$ is modified as well. As a result, the spin connection with torsion transforms as
\begin{equation}
\delta\omega_{\mu+}{}^{ab}=-\tfrac12\bar\epsilon\gamma_\mu\hpsi^{ab}-\tfrac12\rmi\hG^{ab}\bar\epsilon\psi_\mu+\tfrac12g\,\bar\epsilon\gamma_\mu{}^{ab}\varphi+\tfrac12\rmi gL_{ij}\bar\epsilon^i\gamma^{ab}\psi_\mu^j\,.
\label{eq:domegapg}
\end{equation}
The last two terms are not of the Yang-Mills form. According to (\ref{eq:YMsusy}), the variation of a Yang-Mills gauge field contains the spin-1/2 field only in the combination $\bar\epsilon\gamma_\mu\lambda^I$ and the gravitino only in the combination $\bar\epsilon\psi_\mu$, without any $\gamma$-matrices. As a consequence, $\omega_{\mu+}{}^{ab}$ no longer transforms as an $SO(4,1)$ gauge field, and the map (\ref{eq:map}) does not hold in the gauged theory. This cannot be cured by modifying the torsion, since in five dimensions no tensor with the index structure of $\omega_\mu{}^{ab}$ can be constructed from the vielbein alone.\footnote{In three dimensions, such a tensor exists, and the analogous term is absorbed into the torsion by means of $\epsilon_\mu{}^{ab}$ \cite{Andringa:2009yc}.}

The last term in (\ref{eq:domegapg}) has, however, a simple interpretation. It is bilinear in the supersymmetry parameter and the gravitino, and the gravitino is the gauge field of supersymmetry. This is precisely the structure of a gauge transformation $\delta A_\mu=\partial_\mu\Theta+[A_\mu,\Theta]$ in a superalgebra in which the anticommutator of two supersymmetry generators contains the Lorentz generators. The super-Poincar\'e algebra does not have this property, since the anticommutator is of the form $\{Q,Q\}\sim P$. In the anti-de Sitter superalgebra, on the other hand, we have $\{Q,Q\}\sim P+gM+gU$, where $U$ is the generator of the $U(1)$ R-symmetry. This suggests that the gravitino should be treated as one of the Yang-Mills gauge fields, and that the Yang-Mills gauge group should be the supergroup $SU(2,2|1)$, which is the symmetry group of the supersymmetric AdS$_5$ vacuum of the gauged theory.

From this point of view, it is also clear why the Lorentz group was sufficient in the previous section. In the super-Poincar\'e algebra, the generators $P_a$ and $Q_i$ form an ideal, and the components of a Yang-Mills multiplet along the Lorentz generators transform among themselves. The superalgebra of $SU(2,2|1)$ has no such ideal, and the Yang-Mills multiplet can only be considered as a whole. Hence, $\omega_{\mu+}{}^{ab}$ must be accompanied by the gauge fields of the translations, the supersymmetry and the $U(1)$ R-symmetry. The natural candidates for these are the vielbein, the gravitino and the $U(1)$ component of $V_\mu{}^{ij}$, all of which are present in the supergravity multiplet. As we will see, they are completed by the fields of the linear multiplet.

We now present the two multiplets in detail. The linear multiplet consists of the fields
\begin{equation}
\left(L^{ij},\ \varphi^i,\ E_{\mu\nu\rho},\ N\right),
\label{eq:linear}
\end{equation}
where $E_{\mu\nu\rho}$ is a three-form gauge field and $N$ is a real scalar. It has $8+8$ off-shell degrees of freedom. In the gauged theory, the field strength of $B_{\mu\nu}$ picks up a term that is proportional to the three-form gauge field,
\begin{equation}
\hH_{\mu\nu\rho}=3\partial_{[\mu}B_{\nu\rho]}+\tfrac32C_{[\mu}G_{\nu\rho]}+\tfrac12gE_{\mu\nu\rho}-\tfrac34\bar\psi_{[\mu}\gamma_\nu\psi_{\rho]}\,.
\label{eq:Hg}
\end{equation}
We will also use its dual, which is defined as $\hH_{ab}=-\tfrac1{12}\epsilon_{abcde}\hH^{cde}$. The transformation rules of $e_\mu{}^a$, $C_\mu$ and $B_{\mu\nu}$ are still given by (\ref{eq:sugrasusy}), whereas those of the gravitino and the $SU(2)$ gauge field become
\begin{align}
\delta\psi_\mu^i={}&D_\mu(\omega_-)\epsilon^i-\tfrac12\rmi\hG_{\mu\nu}\gamma^\nu\epsilon^i+\tfrac12\rmi gL^{ij}\gamma_\mu\epsilon_j\,,\nn\\
\delta V_\mu{}^{ij}={}&\tfrac12\bar\epsilon^{(i}\gamma^\nu\hpsi_{\mu\nu}^{j)}-\tfrac16\bar\epsilon^{(i}\gamma\cdot\hH\psi_\mu^{j)}-\tfrac14\rmi\bar\epsilon^{(i}\gamma\cdot\hG\psi_\mu^{j)}+\tfrac12g\,\bar\epsilon^{(i}\gamma_\mu\varphi^{j)}+\tfrac34\rmi gL^{ij}\bar\epsilon\psi_\mu\,.
\label{eq:gsusy}
\end{align}
Here and in the rest of this section, $\hH_{\mu\nu\rho}$ and $\omega_{\mu\pm}{}^{ab}$ are defined in terms of (\ref{eq:Hg}). The supercovariant curvatures of the gravitino and the $SU(2)$ gauge field also pick up $g$-dependent terms,
\begin{align}
\hpsi_{\mu\nu}^i={}&2D_{[\mu}(\omega_-)\psi_{\nu]}^i-\rmi\hG_{[\mu|\rho|}\gamma^\rho\psi_{\nu]}^i+\rmi gL^{ij}\gamma_{[\mu}\psi_{\nu]j}\,,\nn\\*
\hV_{\mu\nu}{}^{ij}={}&V_{\mu\nu}{}^{ij}-\bar\psi_{[\mu}^{(i}\gamma^\rho\hpsi_{\nu]\rho}^{j)}+\tfrac16\bar\psi_{[\mu}^{(i}\gamma\cdot\hH\psi_{\nu]}^{j)}+\tfrac14\rmi\bar\psi_{[\mu}^{(i}\gamma\cdot\hG\psi_{\nu]}^{j)}\nn\\*
&-g\,\bar\psi_{[\mu}^{(i}\gamma_{\nu]}\varphi^{j)}-\tfrac34\rmi gL^{ij}\bar\psi_{[\mu}\psi_{\nu]}\,.
\label{eq:ghats}
\end{align}
The transformation rules of the linear multiplet are given by
\begin{align}
\delta L^{ij}={}&\rmi\bar\epsilon^{(i}\varphi^{j)}\,,\nn\\
\delta\varphi^i={}&-\tfrac12\rmi\hDs L^{ij}\epsilon_j-\tfrac12\rmi\widehat{\slashed{E}}\epsilon^i+\tfrac12\big(N+\tfrac32gL^2\big)\epsilon^i+\tfrac14L^{ij}\gamma\cdot\hG\epsilon_j-\tfrac16\rmi L^{ij}\gamma\cdot\hH\epsilon_j\,,\nn\\
\delta E_{\mu\nu\rho}={}&\bar\epsilon\gamma_{\mu\nu\rho}\varphi-3\rmi L_{ij}\bar\psi_{[\mu}^i\gamma_{\nu\rho]}\epsilon^j\,,\nn\\
\delta N={}&\tfrac12\bar\epsilon\hDs\varphi-\tfrac18\bar\epsilon\gamma\cdot\hH\varphi+\tfrac14\rmi L_{ij}\bar\epsilon^i\gamma\cdot\hpsi^j-\tfrac14\rmi gL_{ij}\bar\epsilon^i\varphi^j\,,
\label{eq:linsusy}
\end{align}
where $L^2=L_{ij}L^{ij}$ and $\gamma\cdot\hpsi^i=\gamma^{\mu\nu}\hpsi_{\mu\nu}^i$. The supercovariant derivatives and the supercovariant field strength of the three-form are defined as
\begin{align}
\hD_\mu L^{ij}={}&\partial_\mu L^{ij}+2V_\mu{}^{(i}{}_kL^{j)k}-\rmi\bar\psi_\mu^{(i}\varphi^{j)}\,,\nn\\
\hD_\mu\varphi^i={}&\big(\partial_\mu+\tfrac14\omega_\mu{}^{ab}\gamma_{ab}\big)\varphi^i-V_\mu{}^{ij}\varphi_j+\tfrac12\rmi\hDs L^{ij}\psi_{\mu j}+\tfrac12\rmi\widehat{\slashed{E}}\psi_\mu^i-\tfrac12\big(N+\tfrac32gL^2\big)\psi_\mu^i\nn\\
&-\tfrac14L^{ij}\gamma\cdot\hG\psi_{\mu j}+\tfrac16\rmi L^{ij}\gamma\cdot\hH\psi_{\mu j}\,,\nn\\
\hE^a={}&E^a-\tfrac12\rmi\bar\psi_b\gamma^{ba}\varphi-\tfrac14L_{ij}\bar\psi_b^i\gamma^{abc}\psi_c^j\,,
\label{eq:lincov}
\end{align}
with $E^\mu=-\tfrac1{12}e^{-1}\epsilon^{\mu\nu\rho\sigma\lambda}\partial_\nu E_{\rho\sigma\lambda}$.

Next, we consider the Yang-Mills multiplet with gauge group $SU(2,2|1)$. The non-vanishing commutators of the superalgebra are given by
\begin{alignat}{3}
[M_{ab},M_{cd}]&=4\eta_{[a[c}M_{d]b]}\,,&\qquad[P_a,M_{bc}]&=2\eta_{a[b}P_{c]}\,,&\qquad[P_a,P_b]&=\tfrac12g^2M_{ab}\,,\nn\\
[M_{ab},Q^i]&=-\tfrac12\gamma_{ab}Q^i\,,&\qquad[P_a,Q^i]&=-\tfrac{1}{2\sqrt2}\rmi g\,\delta^{ij}\gamma_aQ_j\,,&\qquad[U,Q^i]&=\tfrac{1}{2\sqrt2}\delta^{ij}Q_j\,.
\label{eq:algebra}
\end{alignat}
The anticommutator of two supersymmetry generators is most conveniently given in terms of two arbitrary anticommuting spinors $\epsilon_1^i$ and $\epsilon_2^i$ as
\begin{equation}
[\bar\epsilon_1Q,\bar\epsilon_2Q]=\tfrac12\bar\epsilon_2\gamma^a\epsilon_1P_a+\tfrac{1}{4\sqrt2}\rmi g\,\delta_{ij}\bar\epsilon_2^i\gamma^{ab}\epsilon_1^jM_{ab}+\tfrac32\rmi g\,\bar\epsilon_2\epsilon_1U\,.
\label{eq:QQ}
\end{equation}
The right-hand side determines the parameters of the translation, the Lorentz transformation and the $U(1)$ transformation that arise from the commutator of two supersymmetry transformations with the parameters $\epsilon_1^i$ and $\epsilon_2^i$. Note that the $U(1)$ generator in (\ref{eq:QQ}) is required by the Jacobi identities. For $g=0$, the generators $M_{ab}$, $P_a$ and $Q_i$ form the super-Poincar\'e algebra. We decompose the gauge field $A_\mu=A_\mu^IT_I$ as
\begin{equation}
A_\mu=\tfrac12A_\mu{}^{ab}M_{ab}+A_\mu{}^aP_a+\bar A_\mu{}^QQ+A_\mu{}^UU\,,
\label{eq:decomp}
\end{equation}
and similarly for $\rho$, $\lambda^i$ and $Y^{ij}$. Since the generators $Q_i$ are fermionic, the components of $A_\mu$, $\rho$ and $Y^{ij}$ along $Q_i$ are fermionic, while those of $\lambda^i$ are bosonic. In the background of the gauged supergravity multiplet, the transformation rules of the Yang-Mills multiplet follow from the superconformal ones \cite{Bergshoeff:2002qk} by using the map of the gauged dilaton Weyl multiplet \cite{Coomans:2012cf} and fixing the gauge as in the previous section. Here, it is important to note that our auxiliary field $Y^{ijI}$ differs from the one that is used in the literature \cite{Bergshoeff:2002qk,Coomans:2012cf,Aksoy:2026tmp}, which we denote by $\cY^{ijI}$. Under the $S$-supersymmetry, the gaugino transforms as $\delta\lambda^{iI}=\rho^I\eta^i$. In the gauged theory, the parameter $\eta^i$ of the compensating $S$-supersymmetry transformation contains the term $-\tfrac12gL^{ij}\epsilon_j$, which is also the origin of the $g$-dependent term in the transformation rule of the gravitino (\ref{eq:gsusy}). Hence, the auxiliary field appears in the transformation rule of $\lambda^{iI}$ only in the combination
\begin{equation}
Y^{ijI}=\cY^{ijI}+\tfrac12g\rho^IL^{ij}\,.
\label{eq:Yshift}
\end{equation}
We take this combination as the auxiliary field of the Yang-Mills multiplet, since the transformation rules of $A_\mu^I$, $\rho^I$ and $\lambda^{iI}$ are then still given by (\ref{eq:YMsusy}) and the gauged theory can be compared directly with the map (\ref{eq:map}) of the ungauged theory. The two auxiliary fields coincide for $g=0$. The transformation rule of $Y^{ijI}$ becomes
\begin{align}
\delta Y^{ijI}={}&-\tfrac12\bar\epsilon^{(i}\hDs\lambda^{j)I}-\tfrac1{24}\bar\epsilon^{(i}\gamma\cdot\hH\lambda^{j)I}-\tfrac12\rmi\bar\epsilon^{(i}f_{JK}{}^I\rho^J\lambda^{j)K}\nn\\*
&+\tfrac12\rmi gL^{ij}\bar\epsilon\lambda^I-\tfrac14\rmi g\,\bar\epsilon^{(i}L^{j)k}\lambda_k^I\,.
\label{eq:dYg}
\end{align}
Since the components along $Q_i$ are fermionic, one should be careful with the signs in the terms that contain the structure constants. For $SU(2,2|1)$, a term such as $f_{JK}{}^I\rho^J\lambda^{iK}$ denotes the component of the commutator $[\rho,\lambda^i]$ along $T_I$, which can be calculated directly by using (\ref{eq:algebra}) and (\ref{eq:QQ}). We therefore write these terms as commutators in the rest of this section.

We are now in a position to give the map. We first note that the last term in (\ref{eq:domegapg}) contains the fields $L_{ij}$, whereas the structure constants in (\ref{eq:algebra}) and (\ref{eq:QQ}) are constant and proportional to $\delta_{ij}$. We therefore use the $SU(2)$ symmetry to impose the gauge condition
\begin{equation}
L^{ij}=\tfrac1{\sqrt2}\delta^{ij}L\,,
\label{eq:Lgauge}
\end{equation}
which breaks the $SU(2)$ R-symmetry to $U(1)$. The $SU(2)$ gauge field is then decomposed as
\begin{equation}
V_\mu{}^{ij}=V^{\prime}_\mu{}^{ij}+\tfrac12\delta^{ij}V_\mu\,,\qquad\delta_{ij}V^{\prime}_\mu{}^{ij}=0\,,
\label{eq:Vdecomp}
\end{equation}
where $V_\mu$ is the gauge field of the $U(1)$ R-symmetry. In order for the gauge condition (\ref{eq:Lgauge}) to be invariant under supersymmetry, one needs to add a compensating $SU(2)$ transformation, which acts on the spinors as $\delta\psi_\mu^i=\Lambda^{ij}\psi_{\mu j}$ and whose parameter is given by
\begin{equation}
\Lambda^{ij}=-\tfrac{1}{2\sqrt2}\rmi L^{-1}\delta^{k(i}\big(\bar\epsilon^{j)}\varphi_k+\bar\epsilon_k\varphi^{j)}\big)\,.
\label{eq:Lambda}
\end{equation}

Before giving the components, we need to explain in which sense the fields of the supergravity multiplet form a Yang-Mills multiplet. In the ungauged theory, the transformation rules of the two multiplets simply coincide. This cannot be the case here, because the gauge group now contains the supersymmetry generators, and the corresponding gauge field is the gravitino up to terms that we determine below. The gravitino transforms into the derivative of the supersymmetry parameter, while no such term is present in the transformation rule of $A_\mu^I$ in (\ref{eq:YMsusy}). It can only come from a gauge transformation whose parameter $\Theta$ is along the supersymmetry generators. Hence, a supersymmetry transformation of the supergravity multiplet corresponds to a supersymmetry transformation of the Yang-Mills multiplet together with an $SU(2,2|1)$ gauge transformation. For the gauge field and the scalar, this means that
\begin{equation}
\delta A_\mu^I=\partial_\mu\Theta^I+[A_\mu,\Theta]^I+\tfrac12\bar\epsilon\gamma_\mu\lambda^I-\tfrac12\rmi\rho^I\bar\epsilon\psi_\mu\,,\qquad
\delta\rho^I=[\rho,\Theta]^I+\tfrac12\rmi\bar\epsilon\lambda^I\,,
\label{eq:dA}
\end{equation}
where the parameter of the gauge transformation is given by
\begin{equation}
\Theta=L^{1/2}\bar\epsilon Q+\rmi L^{-1}\bar\epsilon\varphi\,U\,.
\label{eq:Theta}
\end{equation}
The rules of $\lambda^i$ and $Y^{ij}$ contain, in addition, the compensating $SU(2)$ transformation (\ref{eq:Lambda}), which acts on the indices of $\lambda^i$ and $Y^{ij}$ but not on the index of the generators $Q_i$. The factor $L^{1/2}$ and the component of $\Theta$ along $U$ will become clear when we discuss the individual components. Due to (\ref{eq:QQ}), the commutator $[A_\mu,\Theta]$ gives a contribution to $\delta A_\mu$ along all bosonic generators, although $\Theta$ itself has no component along $M_{ab}$ and $P_a$. In the ungauged theory, there is no such contribution along $M_{ab}$, since the anticommutator of two supersymmetry generators does not contain the Lorentz generators for $g=0$. This is why the gauge transformation was not needed in the previous section. Since a Yang-Mills action is invariant under gauge transformations with arbitrary parameters, including the field-dependent ones, the gauge transformation (\ref{eq:Theta}) plays no role in the construction of invariants.

We now turn to the components, into which the remaining scalar $L$ can be absorbed. This is most easily seen for the translations. When $L$ is constant and $\varphi^i$ vanishes, we only have $\delta e_\mu{}^a=\tfrac12\bar\epsilon\gamma^a\psi_\mu$. This is not of the form $\bar\epsilon\gamma_\mu\lambda^a$, since the index $\mu$ is carried by the gravitino and not by the $\gamma$-matrix. It is instead the contribution of $[A_\mu,\Theta]$ along $P_a$. In general, using $\delta L=\tfrac1{\sqrt2}\rmi\delta_{ij}\bar\epsilon^i\varphi^j$, we find
\begin{equation}
\delta\big(Le_\mu{}^a\big)=\tfrac12L^{1/2}\bar\epsilon\gamma^aA_\mu{}^Q+\tfrac12\bar\epsilon\gamma_\mu\lambda^a\,,
\label{eq:dLe}
\end{equation}
where
\begin{equation}
A_\mu{}^{Qi}=L^{1/2}\psi_\mu^i-\tfrac1{\sqrt2}\rmi L^{-1/2}\delta^{ij}\gamma_\mu\varphi_j\,,\qquad
\lambda^{ia}=-\tfrac1{\sqrt2}\rmi\delta^{ij}\gamma^a\varphi_j\,.
\label{eq:AQ}
\end{equation}
The first term in (\ref{eq:dLe}) is the component of $[A_\mu,\Theta]$ along $P_a$, which follows from (\ref{eq:QQ}) with $\epsilon_1^i=A_\mu{}^{Qi}$ and $\epsilon_2^i=L^{1/2}\epsilon^i$. The second term is the gaugino term in (\ref{eq:dA}), and there is no term of the form $\rho^a\bar\epsilon\psi_\mu$. We conclude that $Le_\mu{}^a$ is the gauge field of the translations and that the corresponding scalar vanishes. We also learn that the gauge field of supersymmetry is not the gravitino itself but the combination given in (\ref{eq:AQ}).

The auxiliary field along $P_a$ is obtained from the transformation rule of $\lambda^{ia}$, which follows from that of $\varphi^i$. Here, one should keep in mind that the gauge transformation with the parameter $\Theta$ acts on the gaugino as well. Its contribution $[\lambda^i,\Theta]$ does not vanish along $P_a$, since the gaugino has a component along the supersymmetry generators, which we give in (\ref{eq:lambdaQ}). Similarly, the covariant derivative $D_\mu\rho$ has a component along $P_a$ even though $\rho^a$ vanishes. Taking these contributions into account, we find
\begin{equation}
Y^{ija}=\tfrac1{2\sqrt2}\delta^{ij}L\,\cE^a-L\hV^{\prime aij}\,,
\label{eq:Ya}
\end{equation}
where $\cE_\mu$ and $\hV^{\prime}_\mu{}^{ij}$ are given in (\ref{eq:cE}) and (\ref{eq:defs}) below. Since the gauge transformation mixes the components along different generators, the fields along $P_a$ do not form a multiplet by themselves, and the transformation rules can only be checked for the $SU(2,2|1)$ multiplet as a whole.

Next, we consider the $U(1)$ R-symmetry. Since the anticommutator of two supersymmetry generators contains $U$, the Yang-Mills multiplet must have a component along this generator. This component is provided by the composite vector multiplet $(A_\mu^c,\rho^c,\lambda^{ci},Y^{cij})$ that is constructed from the linear multiplet \cite{Coomans:2012cf,Ozkan:2013uk,Ozkan:2013nwa,Ozkan:2016csy}. This is the same map that was used in the construction of the Ricci scalar squared invariant \cite{Ozkan:2013nwa}. In order to see why it appears here, we first note that the $U(1)$ component cannot be an independent vector multiplet, because $U$ acts on the supersymmetry generators. The transformation rule of the gravitino already contains the term $-\tfrac12V_\mu\delta^{ij}\epsilon_j$, and therefore the $U(1)$ gauge field must contain $\sqrt2V_\mu$. On the other hand, $V_\mu$ does not transform as a Yang-Mills gauge field by itself, since its transformation rule contains the term $\tfrac12\delta_{ij}\bar\epsilon^i\gamma^\nu\hpsi_{\mu\nu}^j$, which is not of the form $\bar\epsilon\gamma_\mu\lambda$. The missing term is provided by the three-form of the linear multiplet. It follows from (\ref{eq:linsusy}) that the transformation rule of $\hE_\mu$ contains the term $\tfrac1{4\sqrt2}L\delta_{ij}\bar\epsilon^i\gamma_\mu{}^{\nu\rho}\hpsi_{\nu\rho}^j$. Using the identity $\gamma_\mu\gamma^{\nu\rho}\hpsi_{\nu\rho}^i=\gamma_\mu{}^{\nu\rho}\hpsi_{\nu\rho}^i+2\gamma^\nu\hpsi_{\mu\nu}^i$, we find
\begin{equation}
\delta\big(\sqrt2V_\mu+2L^{-1}\hE_\mu\big)=\tfrac1{2\sqrt2}\delta_{ij}\bar\epsilon^i\gamma_\mu\gamma\cdot\hpsi^j+\cdots\,,
\label{eq:dVE}
\end{equation}
where the dots denote the terms that do not contain the gravitino curvature. This is of the Yang-Mills form, and the combination on the left-hand side is the one that appears in the gauge field of the composite vector multiplet.

In the gauge (\ref{eq:Lgauge}), the composite vector multiplet is given by
\begin{align}
A_\mu^c={}&\sqrt2V_\mu+\cE_\mu+\rmi L^{-1}\bar\psi_\mu\varphi\,,\nn\\
\rho^c={}&2L^{-1}N+\tfrac1{\sqrt2}\rmi L^{-2}\delta_{ij}\bar\varphi^i\varphi^j\,,\nn\\
\lambda^{ci}={}&-2\rmi L^{-1}\big(\hDs\varphi^i+\gamma^\mu\hV^{\prime}_\mu{}^{ij}\varphi_j\big)+\rmi L^{-2}\hDs L\,\varphi^i+\tfrac12L^{-1}\gamma\cdot\hG\varphi^i+\tfrac16\rmi L^{-1}\gamma\cdot\hH\varphi^i\nn\\
&-\tfrac1{\sqrt2}\delta^{ij}\big(\gamma\cdot\hpsi_j+2g\varphi_j\big)+\tfrac1{\sqrt2}L^{-1}\delta^{ij}\big(\rho^c+\rmi\slashed{\cE}\big)\varphi_j\,,\nn\\
Y^{cij}={}&\tfrac1{\sqrt2}\delta^{ij}\Big(-\tfrac12R(\omega_+)+\tfrac14\hG_{ab}\hG^{ab}+4\hH_{ab}\hH^{ab}+L^{-1}D^a\hD_aL-\tfrac12L^{-2}\hD_aL\hD^aL\nn\\
&\qquad\quad-\hV^{\prime}_a{}^{kl}\hV^{\prime a}{}_{kl}-\tfrac14(\rho^c)^2-\tfrac14\cE_a\cE^a+2gN+\tfrac14g^2L^2\Big)+\sqrt2L^{-1}\delta^{k(i}D^a\big(L\hV^{\prime}_{ak}{}^{j)}\big)\nn\\
&+\cE^a\hV^{\prime}_a{}^{ij}-\tfrac1{\sqrt2}\rmi L^{-1}\delta^{k(i}\bar\varphi_k\lambda^{cj)}+\tfrac14\rmi gL^{-1}\big(\delta^{ij}\delta_{kl}\bar\varphi^k\varphi^l-4\bar\varphi^{(i}\varphi^{j)}\big)+Y_\psi^{ij}\,,
\label{eq:composite}
\end{align}
where $\cE_\mu$ is defined as
\begin{equation}
\cE_\mu=2L^{-1}\hE_\mu-\tfrac1{\sqrt2}L^{-2}\delta_{ij}\bar\varphi^i\gamma_\mu\varphi^j\,.
\label{eq:cE}
\end{equation}
The last term in $Y^{cij}$ consists of the terms that contain the gravitino explicitly,
\begin{align}
Y_\psi^{ij}={}&-\rmi L^{-1}\bar\psi^{a(i}\hD_a\varphi^{j)}+\rmi L^{-2}\hD_aL\big(\bar\psi^{a(i}\varphi^{j)}-\tfrac12\delta^{ij}\delta_{kl}\bar\psi^{ak}\varphi^l\big)-\rmi L^{-1}\delta^{ij}\delta_{kl}\bar\psi^{ak}\hV^{\prime}_a{}^{lm}\varphi_m\nn\\*
&-\tfrac14L^{-1}\bar\varphi^{(i}\big(\rmi\hH^{abc}\gamma_{bc}-2\hG^{ab}\gamma_b\big)\psi_a^{j)}-\tfrac1{\sqrt2}\big(\delta^{k(i}\bar\psi^a_k\gamma^b\hpsi_{ab}^{j)}+\delta^{ij}\bar\psi^a\gamma^b\hpsi_{ab}\big)\nn\\*
&-\tfrac1{4\sqrt2}\rmi\delta^{ij}\hG^{ab}\bar\psi_a\psi_b-\tfrac1{2\sqrt2}g\big(3\delta^{k(i}\bar\psi^a_k\gamma_a\varphi^{j)}+\delta^{ij}\bar\psi^a\gamma_a\varphi\big)+\tfrac18\rmi gL\delta^{ij}\delta_{kl}\bar\psi_a^k\gamma^{ab}\psi_b^l\,.
\label{eq:Ypsi}
\end{align}
Here, $D_a$ contains the spin connection $\omega_\mu{}^{ab}$ and the $U(1)$ gauge field $V_\mu$, the curvature scalar is defined as $R(\omega_+)=e_a{}^\mu e_b{}^\nu R_{\mu\nu}{}^{ab}(\omega_+)$, and we have
\begin{align}
\hD_\mu L={}&\partial_\mu L-\tfrac1{\sqrt2}\rmi\delta_{ij}\bar\psi_\mu^i\varphi^j\,,\nn\\
\hV^{\prime}_\mu{}^{ij}={}&V^{\prime}_\mu{}^{ij}+\tfrac{1}{2\sqrt2}\rmi L^{-1}\delta^{k(i}\big(\bar\psi_\mu^{j)}\varphi_k+\bar\psi_{\mu k}\varphi^{j)}\big)\,.
\label{eq:defs}
\end{align}
These expressions are exact in the fermions. They follow from those of \cite{Aksoy:2026tmp}, where some of the fermionic terms given in \cite{Ozkan:2013uk} were corrected, by using the map of the gauged dilaton Weyl multiplet \cite{Coomans:2012cf} and the gauge condition (\ref{eq:Lgauge}). We have verified them by an explicit calculation of the supersymmetry transformations. Note that $Y^{cij}$ contains the term $2gN$ due to the definition (\ref{eq:Yshift}), whereas the corresponding term in $\cY^{cij}$ is $gN$.

The last term in $A_\mu^c$ contains the gravitino and transforms into the derivative of the supersymmetry parameter, which is the origin of the component of $\Theta$ along $U$ in (\ref{eq:Theta}). The composite vector multiplet is an abelian multiplet, and there is no commutator term in the transformation rule of $A_\mu^c$. In the $SU(2,2|1)$ multiplet, on the other hand, the commutator $[A_\mu,\Theta]$ has a component along $U$ due to (\ref{eq:QQ}). By using (\ref{eq:AQ}), we find that it is given by
\begin{equation}
\tfrac32\rmi gL^{1/2}\bar\epsilon A_\mu{}^Q=\tfrac32\rmi gL\bar\epsilon\psi_\mu-\tfrac3{2\sqrt2}g\delta_{ij}\bar\epsilon^i\gamma_\mu\varphi^j\,.
\label{eq:QQU}
\end{equation}
Since $A_\mu^U=A_\mu^c$, this contribution must be compensated by the scalar and the gaugino, which are therefore given by
\begin{equation}
\rho^U=\rho^c+3gL\,,\qquad
\lambda^{iU}=\lambda^{ci}-\tfrac3{\sqrt2}g\delta^{ij}\varphi_j\,.
\label{eq:rhoU}
\end{equation}
The composite vector multiplet thus provides the $U(1)$ component of the Yang-Mills multiplet, just as the fields in (\ref{eq:map}) provide its Lorentz components. Since $Y^{cij}$ contains the Ricci scalar, this component will give rise to the Ricci scalar squared invariant in the action.

It remains to consider the Lorentz generators. The component of $[A_\mu,\Theta]$ along $M_{ab}$ follows from (\ref{eq:QQ}) and (\ref{eq:AQ}), and it is given by
\begin{equation}
[A_\mu,\Theta]^{ab}=\tfrac12\rmi gL_{ij}\bar\epsilon^i\gamma^{ab}\psi_\mu^j+\tfrac14g\,\bar\epsilon\gamma^{ab}\gamma_\mu\varphi\,.
\label{eq:QQM}
\end{equation}
The first term is the last term in (\ref{eq:domegapg}). The other term in (\ref{eq:domegapg}) that is not of the Yang-Mills form is the one that contains $\varphi^i$. By using the identity $\gamma_\mu\gamma^{ab}+\gamma^{ab}\gamma_\mu=2\gamma_\mu{}^{ab}$, it can be written as the sum of the second term in (\ref{eq:QQM}) and a term of the form $\bar\epsilon\gamma_\mu\lambda^{ab}$. The transformation rule (\ref{eq:domegapg}) then becomes
\begin{equation}
\delta\omega_{\mu+}{}^{ab}=[A_\mu,\Theta]^{ab}+\tfrac12\bar\epsilon\gamma_\mu\big(-\hpsi^{ab}+\tfrac12g\gamma^{ab}\varphi\big)-\tfrac12\rmi\hG^{ab}\bar\epsilon\psi_\mu\,,
\label{eq:domegaYM}
\end{equation}
which is precisely of the form (\ref{eq:dA}). Hence, the gauge field and the scalar are still given by $\omega_{\mu+}{}^{ab}$ and $\hG^{ab}$, whereas the gaugino picks up a $g$-dependent term,
\begin{equation}
\lambda^{iab}=-\hpsi^{iab}+\tfrac12g\gamma^{ab}\varphi^i\,.
\label{eq:lambdaM}
\end{equation}
Note that the transformation rule of $\hG^{ab}$ does not contain any $g$-dependent term. This is in agreement with (\ref{eq:dA}), since the contribution of the last term in (\ref{eq:lambdaM}) is cancelled by the component of $[\rho,\Theta]$ along $M_{ab}$. The auxiliary field is found as in the case of the translations. The last term in (\ref{eq:lambdaM}) gives rise to terms with $\hG^{ab}$ and $\hH^{ab}$ in the transformation rule of $\lambda^{iab}$. When the contribution of $[\lambda^i,\Theta]$ along $M_{ab}$ is taken into account, the terms with $\hG^{ab}$ cancel, while those with $\hH^{ab}$ add up, and we find
\begin{equation}
Y^{ijab}=-\hV^{ijab}+2gL^{ij}\hH^{ab}\,.
\label{eq:YLorentz}
\end{equation}

We can now collect our results. Labelling the components as in (\ref{eq:decomp}), those along the bosonic generators $M_{ab}$, $P_a$ and $U$ are given by
\begin{align}
\left(A_\mu,\ \rho,\ \lambda^i,\ Y^{ij}\right)^{ab}\ \longleftrightarrow\ {}&\Big(\omega_{\mu+}{}^{ab},\ \ \hG^{ab},\ \ -\hpsi^{iab}+\tfrac12g\gamma^{ab}\varphi^i,\ \ -\hV^{ijab}+2gL^{ij}\hH^{ab}\Big)\,,\nn\\
\left(A_\mu,\ \rho,\ \lambda^i,\ Y^{ij}\right)^{a}\ \longleftrightarrow\ {}&\Big(Le_\mu{}^a,\ \ 0,\ \ -\tfrac1{\sqrt2}\rmi\delta^{ij}\gamma^a\varphi_j,\ \ \tfrac1{2\sqrt2}\delta^{ij}L\,\cE^a-L\hV^{\prime aij}\Big)\,,\nn\\
\left(A_\mu,\ \rho,\ \lambda^i,\ Y^{ij}\right)^{U}\ \longleftrightarrow\ {}&\Big(A_\mu^c,\ \ \rho^c+3gL,\ \ \lambda^{ci}-\tfrac3{\sqrt2}g\delta^{ij}\varphi_j,\ \ Y^{cij}+\tfrac3{2\sqrt2}gL\delta^{ij}\rho^U\Big)\,,
\label{eq:gmap}
\end{align}
where $\rho^U$ is given in (\ref{eq:rhoU}). The gauge field and the scalar along $Q_i$ are given by
\begin{equation}
\left(A_\mu,\ \rho\right)^{Qi}\ \longleftrightarrow\ \Big(L^{1/2}\psi_\mu^i-\tfrac1{\sqrt2}\rmi L^{-1/2}\delta^{ij}\gamma_\mu\varphi_j,\ \ -\tfrac1{\sqrt2}L^{-1/2}\delta^{ij}\varphi_j\Big)\,.
\label{eq:gmapQ}
\end{equation}
The gaugino along $Q_i$ carries two spinor indices, and it is determined by the transformation rule of $\rho^{Qi}$. By using (\ref{eq:dA}) and (\ref{eq:algebra}), we have
\begin{align}
-\tfrac1{\sqrt2}L^{-1/2}\delta^{ij}\delta\varphi_j={}&L^{1/2}\big(\tfrac14\gamma\cdot\hG\epsilon^i-\tfrac1{2\sqrt2}\rho^U\delta^{ij}\epsilon_j\big)+\tfrac12\rmi\big(\bar\epsilon\lambda\big)^{Qi}\nn\\*
&+\tfrac18\rmi L^{-3/2}\delta^{ij}\delta_{kl}\big(\bar\varphi^k\varphi^l+\bar\varphi^k\gamma_\mu\varphi^l\,\gamma^\mu\big)\epsilon_j\,,
\label{eq:drhoQ}
\end{align}
where $\delta\varphi^i$ is given in (\ref{eq:linsusy}). The first term on the right-hand side is due to the component of $\Theta$ along $Q_i$, while the last term collects the contributions of $\delta L$, of the compensating $SU(2)$ transformation (\ref{eq:Lambda}) and of the component of $\Theta$ along $U$. For an arbitrary spinor $\zeta^i$, we find
\begin{equation}
\big(\bar\zeta\lambda\big)^{Qi}\ \longleftrightarrow\ 2L^{1/2}\big(\cM\zeta\big)^i\,,
\label{eq:lambdaQ}
\end{equation}
where
\begin{align}
\big(\cM\zeta\big)^i={}&\tfrac18\rmi\gamma\cdot\hG\zeta^i-\tfrac1{12}\gamma\cdot\hH\zeta^i-\tfrac14L^{-1}\hDs L\,\zeta^i-\tfrac12\gamma^\mu\hV^{\prime}_\mu{}^{ij}\zeta_j+\tfrac1{4\sqrt2}\delta^{ij}\big(\slashed{\cE}-\rmi\rho^U\big)\zeta_j\,.
\label{eq:M}
\end{align}
Note that the last term in (\ref{eq:drhoQ}) is absorbed into $\rho^U$ and $\cE_\mu$, which contain terms bilinear in $\varphi^i$. Finally, the auxiliary field along $Q_k$ is determined by the transformation rule of (\ref{eq:lambdaQ}). In terms of the gaugini in (\ref{eq:gmap}), it is given by
\begin{equation}
\big(Y^{ij}\big)^{Qk}\ \longleftrightarrow\ -\tfrac14L^{1/2}\Big(\varepsilon^{k(i}\gamma_{ab}\lambda^{j)ab}-\sqrt2\,\delta^{k(i}\lambda^{j)U}+g\,\delta^{k(i}\delta^{j)l}\varphi_l\Big)\,.
\label{eq:YQ}
\end{equation}

We have verified that the fields given in (\ref{eq:gmap})--(\ref{eq:YQ}) transform under supersymmetry as the components of a Yang-Mills multiplet with gauge group $SU(2,2|1)$. More precisely, they transform according to (\ref{eq:YMsusy}) and (\ref{eq:dYg}), supplemented with the $SU(2,2|1)$ gauge transformation (\ref{eq:Theta}) and, for $\lambda^i$ and $Y^{ij}$, with the compensating $SU(2)$ transformation (\ref{eq:Lambda}). The transformation rules hold to all orders in the fermions and for arbitrary off-shell configurations of the fields.

A few comments are in order. First, for $g=0$, the first line of (\ref{eq:gmap}) reduces to the map (\ref{eq:map}) of the ungauged theory, and the components along $M_{ab}$ transform among themselves. Second, all fields of the gauged supergravity multiplet take part in the map. The fields $B_{\mu\nu}$ and $C_\mu$ enter through the torsion and through the scalar $\hG^{ab}$, respectively, while the fields of the linear multiplet are needed for the components along $P_a$, $Q_i$ and $U$. Third, the supersymmetric AdS$_5$ vacuum of the gauged theory has constant $L$, $N=-\tfrac32gL^2$ and $R_{\mu\nu}{}^{ab}=-g^2L^2e_{[\mu}{}^ae_{\nu]}{}^b$, with all other fields vanishing. In this background, $\rho$, $\lambda^i$ and $Y^{ij}$ vanish. The same is true for the $SU(2,2|1)$ curvature $F_{\mu\nu}$, whose Lorentz component contains the combination $R_{\mu\nu}{}^{ab}(\omega_+)+g^2L^2e_{[\mu}{}^ae_{\nu]}{}^b$. The vacuum is thus the trivial configuration of the Yang-Mills multiplet, as expected from a gauge group that is the symmetry group of the vacuum. This concludes our discussion of the map between the gauged supergravity multiplet and the Yang-Mills multiplet.

\section{The Gauged Riemann Squared Invariant}
\label{sec:invariant}

In this section, we use the map to construct the supersymmetric completion of the Riemann tensor squared in gauged supergravity. Since the map holds off-shell, all we need is an action for the Yang-Mills multiplet in the background of the gauged supergravity multiplet. We first present this action for an arbitrary gauge group, because the terms that are due to the gauging do not depend on the choice of the gauge group. We then take the gauge group to be $SU(2,2|1)$ and use the map to obtain the gauged Riemann squared invariant. Finally, we show that the result agrees with a particular combination of the known curvature squared invariants.

In the ungauged theory, the Yang-Mills action was obtained in \cite{Bergshoeff:2011xn} by a circle reduction of the six-dimensional action, and in \cite{Ozkan:2013uk} by using the superconformal tensor calculus in five dimensions. Here, we also work directly in five dimensions, which allows us to include the gauging. We first observe that the supergravity multiplet itself contains a vector multiplet \cite{Bergshoeff:2001hc}, which is given by
\begin{equation}
\left(A_\mu,\ \rho,\ \lambda^i,\ Y^{ij}\right)=\left(C_\mu,\ 1,\ 0,\ 0\right).
\label{eq:Cmult}
\end{equation}
For these fields, we have $\hF_{\mu\nu}=\hG_{\mu\nu}$, and the transformation rules (\ref{eq:YMsusy}) and (\ref{eq:dYg}) reduce to that of $C_\mu$ in (\ref{eq:sugrasusy}). Note that $Y^{ij}$ vanishes for this multiplet due to the definition (\ref{eq:Yshift}), whereas the auxiliary field $\cY^{ij}$ is given by $-\tfrac12gL^{ij}$ \cite{Coomans:2012cf}. On the other hand, the superconformal action for vector multiplets is cubic in the vector multiplets \cite{Bergshoeff:2002qk,Bergshoeff:2004kh}. The action for the Yang-Mills multiplet is therefore obtained by identifying one of the three multiplets with (\ref{eq:Cmult}). It is given by
\begin{align}
e^{-1}\cL_{\rm YM}={}&a_{IJ}\Big[Y^I_{ij}Y^{ijJ}-\tfrac12D_\mu\rho^ID^\mu\rho^J-\tfrac14\big(F_{\mu\nu}^I-\rho^IG_{\mu\nu}\big)\big(F^{\mu\nu J}-\rho^JG^{\mu\nu}\big)\nn\\*
&-2H^{\mu\nu}\rho^I\big(F_{\mu\nu}^J-\tfrac12\rho^JG_{\mu\nu}\big)-\tfrac18e^{-1}\epsilon^{\mu\nu\rho\sigma\lambda}C_\mu F_{\nu\rho}^IF_{\sigma\lambda}^J\nn\\*
&-\tfrac12\bar\lambda^I\slashed D\lambda^J-\tfrac1{24}\bar\lambda^I\gamma\cdot\hH\lambda^J-\tfrac12\rmi\bar\lambda^If_{KL}{}^J\rho^K\lambda^L\nn\\*
&-\tfrac18\big(F_{\nu\rho}^I+\hF_{\nu\rho}^I-\rho^I(G_{\nu\rho}+\hG_{\nu\rho})\big)\bar\psi_\mu\gamma^{\nu\rho}\gamma^\mu\lambda^J+\tfrac14\rmi\big(D_\nu\rho^I+\hD_\nu\rho^I\big)\bar\psi_\mu\gamma^\nu\gamma^\mu\lambda^J\nn\\
&-g\Big(N\rho^I\rho^J+2L_{ij}\rho^IY^{ijJ}-\tfrac14\rmi L_{ij}\bar\lambda^{iI}\lambda^{jJ}-2\rmi\rho^I\bar\varphi\lambda^J-L_{ij}\rho^I\bar\psi_\mu^i\gamma^\mu\lambda^{jJ}\nn\\*
&\qquad+\tfrac12\rho^I\rho^J\bar\psi_\mu\gamma^\mu\varphi+\tfrac14\rmi L_{ij}\rho^I\rho^J\bar\psi_\mu^i\gamma^{\mu\nu}\psi_\nu^j\Big)+\tfrac12g^2L^2\rho^I\rho^J\Big]\,,
\label{eq:LYM}
\end{align}
where $a_{IJ}$ is an invariant metric on the Lie algebra of the gauge group and $\slashed D=\gamma^\mu D_\mu(\omega)$. The field strength $H_{\mu\nu\rho}$, which does not contain the gravitino bilinear in (\ref{eq:Hg}), and its dual are defined as
\begin{equation}
H_{\mu\nu\rho}=3\partial_{[\mu}B_{\nu\rho]}+\tfrac32C_{[\mu}G_{\nu\rho]}+\tfrac12gE_{\mu\nu\rho}\,,\qquad
H_{ab}=-\tfrac1{12}\epsilon_{abcde}H^{cde}\,.
\label{eq:Hdual}
\end{equation}
The first four lines of (\ref{eq:LYM}) do not depend explicitly on $g$, while the last two lines are due to the gauging. Note that the action is written in terms of the auxiliary field $Y^{ijI}$ that we defined in (\ref{eq:Yshift}). In order to compare it with the literature, one should express it in terms of $\cY^{ijI}$. The terms that contain the auxiliary field and the last term in (\ref{eq:LYM}) then combine into $a_{IJ}\big(\cY^I_{ij}\cY^{ijJ}-gL_{ij}\rho^I\cY^{ijJ}-\tfrac14g^2L^2\rho^I\rho^J\big)$. For $g=0$, this is the action that was used in \cite{Bergshoeff:2011xn,Ozkan:2013uk} to obtain the Riemann squared invariant of the ungauged theory. In these references, the terms that contain $H_{\mu\nu}$ are written in terms of $B_{\mu\nu}$ by means of a partial integration. We have verified that the action (\ref{eq:LYM}) is invariant under supersymmetry to all orders in the fermions.

We now take the gauge group to be $SU(2,2|1)$. Since the invariance of the action (\ref{eq:LYM}) only relies on the invariance of the metric, the action can also be used for a supergroup. In this case, $a_{IJ}\Phi^I\Psi^J$ denotes the supertrace of the product of $\Phi=\Phi^IT_I$ and $\Psi=\Psi^IT_I$. The invariant metric of $SU(2,2|1)$ is unique up to normalization, and we take the supertrace in the fundamental representation. Using the algebra (\ref{eq:algebra}) and (\ref{eq:QQ}), we find for an element $\Phi$ that is decomposed as in (\ref{eq:decomp})
\begin{equation}
a_{IJ}\Phi^I\Phi^J=-\tfrac12\Phi^{ab}\Phi_{ab}+\tfrac12g^2\Phi^a\Phi_a+\tfrac16\Phi^U\Phi^U-\tfrac1{\sqrt2}\rmi g\,\delta_{ij}\bar\Phi^{Qi}\Phi^{Qj}\,.
\label{eq:metric}
\end{equation}
Note that the components along $P_a$ and $Q_i$ drop out for $g=0$. In this case, the Lorentz and the $U(1)$ components are separately invariant, and their relative coefficient is arbitrary. In the gauged theory, on the other hand, this coefficient is fixed by $SU(2,2|1)$.

Next, we substitute the map (\ref{eq:gmap})--(\ref{eq:YQ}) into the action (\ref{eq:LYM}). The Lorentz components give rise to the square of the Riemann tensor, as in the ungauged theory. The $U(1)$ component, on the other hand, gives rise to the square of the Ricci scalar. This is due to the auxiliary field $Y^{cij}$ of the composite vector multiplet given in (\ref{eq:composite}). In fact, the action (\ref{eq:LYM}) for the composite vector multiplet is the Ricci scalar squared invariant $\cL_{R^2}$ \cite{Ozkan:2013nwa,Aksoy:2026tmp}. Since the $U(1)$ component in (\ref{eq:gmap}) differs from the composite vector multiplet only by $g$-dependent terms, this invariant appears with the coefficient $\tfrac16$ of the metric (\ref{eq:metric}). The components along $P_a$ and $Q_i$, on the other hand, only give rise to terms that are proportional to $g$. Here, it is important to note that the gaugino is bosonic along $Q_i$. As a consequence, its kinetic term and the other terms in (\ref{eq:LYM}) that are quadratic in the gaugino contribute to the bosonic part of the action as well. This has no analogue in the ungauged theory. In order to evaluate these terms, it is convenient to contract the gaugino with arbitrary anticommuting spinors as in (\ref{eq:lambdaQ}), after which the metric (\ref{eq:metric}) can be used directly.

Since the Ricci scalar squared invariant is supersymmetric by itself, it can be subtracted, and we define the gauged Riemann squared invariant as
\begin{equation}
\cL_{\rm Riem^2}=\cL_{\rm YM}^{SU(2,2|1)}-\tfrac16\cL_{R^2}\,.
\label{eq:Riemdef}
\end{equation}
Up to a total derivative, we find that its bosonic part is given by
\begin{align}
e^{-1}\cL_{\rm Riem^2}={}&\tfrac18\big(R_{\mu\nu}{}^{ab}(\omega_+)-G_{\mu\nu}G^{ab}\big)\big(R^{\mu\nu}{}_{ab}(\omega_+)-G^{\mu\nu}G_{ab}\big)+\tfrac14D_\mu(\omega_+)G^{ab}D^\mu(\omega_+)G_{ab}\nn\\*
&-\tfrac12V_{\mu\nu}{}^{ij}V^{\mu\nu}{}_{ij}+H^{\mu\nu}G^{ab}\big(R_{\mu\nu ab}(\omega_+)-\tfrac12G_{\mu\nu}G_{ab}\big)\nn\\*
&+\tfrac1{16}e^{-1}\epsilon^{\mu\nu\rho\sigma\lambda}C_\mu R_{\nu\rho}{}^{ab}(\omega_+)R_{\sigma\lambda ab}(\omega_+)\nn\\*
&-g\Big(\tfrac12N\big(R(\omega_+)-2G_{ab}G^{ab}\big)+\tfrac12L_{ij}V_{ab}{}^{ij}G^{ab}+E^aD^b(\omega_+)\big(G_{ab}-2H_{ab}\big)\Big)\nn\\*
&+g^2\Big(\tfrac14D_aL^{ij}D^aL_{ij}+\tfrac18L^2G_{ab}G^{ab}+\tfrac32N^2+\tfrac12E_aE^a\Big)-\tfrac18g^4L^4\,.
\label{eq:Riem2}
\end{align}
The first three lines do not depend explicitly on $g$. They come from the Lorentz components only and, up to normalization, they have the same form as the Riemann squared invariant of the ungauged theory \cite{Bergshoeff:2011xn,Ozkan:2013uk}. The gauging modifies these terms only through the field strength $H_{\mu\nu\rho}$, which now contains the three-form $E_{\mu\nu\rho}$. The last two lines are obtained by collecting the contributions of all components. Although we have used the gauge condition (\ref{eq:Lgauge}) in the map, the result (\ref{eq:Riem2}) is $SU(2)$ covariant, and it holds for arbitrary $L^{ij}$. As in the ungauged theory, the $SU(2)$ gauge field $V_\mu{}^{ij}$, which is auxiliary in the two-derivative theory, acquires a kinetic term. The fermionic terms of the invariant follow from (\ref{eq:LYM}) in the same way, since the map holds to all orders in the fermions.

Finally, we compare (\ref{eq:Riem2}) with the known curvature squared invariants of gauged supergravity. For this purpose, we expand the torsionful curvatures and covariant derivatives, and we use the Bianchi identity \cite{Aksoy:2026tmp}
\begin{equation}
\nabla^bH_{ab}=-\tfrac1{16}\epsilon_{abcde}G^{bc}G^{de}+\tfrac12gE_a\,.
\label{eq:Bianchi}
\end{equation}
Up to a total derivative, we then find
\begin{equation}
\cL_{\rm Riem^2}=\cLW-\cL_{\log}\,,
\label{eq:match}
\end{equation}
where $\cLW$ and $\cL_{\log}$ are the supersymmetric completions of the Weyl tensor squared \cite{Hanaki:2006pj,Ozkan:2013uk} and of the Ricci tensor squared \cite{Butter:2014xxa,Gold:2023dfe,Gold:2023ykx}, respectively. The bosonic parts of the gauged invariants were given in \cite{Gold:2023ymc,Gold:2025ttt}, and we use the form and the normalization of \cite{Aksoy:2026tmp}. In the combination (\ref{eq:match}), the terms quadratic in the Ricci tensor and in the Ricci scalar cancel, and only the square of the Riemann tensor remains. This is precisely the combination that was identified with the gauged Riemann squared invariant in \cite{Gold:2025ttt}. Here, it follows directly from the Yang-Mills action. In terms of the latter, we have
\begin{equation}
\cL_{\rm YM}^{SU(2,2|1)}=\cLW-\cL_{\log}+\tfrac16\cL_{R^2}\,.
\label{eq:YMmatch}
\end{equation}
In particular, the terms that contain $E_a$ agree with those of \cite{Aksoy:2026tmp}, where they arise from the $g$-dependent term in the Bianchi identity (\ref{eq:Bianchi}). As a further check, we note that the action (\ref{eq:LYM}) is quadratic in the fields $F_{\mu\nu}^I$, $\rho^I$, $\lambda^{iI}$ and $Y^{ijI}$, which vanish in the supersymmetric AdS$_5$ vacuum as we have seen in the previous section. The combination (\ref{eq:YMmatch}) therefore does not modify the vacuum. This is in agreement with \cite{Aksoy:2026tmp}, where the vacuum was found to depend on the coefficients $\beta$ and $\zeta$ of $\cL_{\log}$ and $\cL_{R^2}$ only through the combination $\beta+6\zeta$, which vanishes for (\ref{eq:YMmatch}). This concludes our construction of the gauged Riemann squared invariant.

\section{The Gauged Riemann Squared Invariant Coupled to \texorpdfstring{$n$}{n} Vector Multiplets}
\label{sec:vector}

In this section, we couple the gauged Riemann squared invariant to $n$ abelian vector multiplets. In the ungauged theory, this was done in \cite{Ozkan:2013nwa} by using the map (\ref{eq:map}). In the gauged theory, the coupling of the curvature squared invariants to additional multiplets was pointed out as an extension in \cite{Gold:2023ymc,Gold:2025ttt}. In the standard Weyl multiplet, such couplings were used in \cite{Hristov:2025ygn} to study $a$-maximization, and they are also of interest for the higher-derivative corrections to black holes with multiple electric charges \cite{Cassani:2023vsa}. The map that we presented in Section \ref{sec:gauged} makes this coupling straightforward. The superconformal action is cubic in the vector multiplets, but only two of them are needed for the Yang-Mills multiplet. In the previous section, we identified the third one with the fields of the supergravity multiplet by means of (\ref{eq:Cmult}). Here, we keep it as an independent multiplet. Since the map holds off-shell, it is not modified by the presence of the additional multiplets.

We consider $n$ abelian vector multiplets $(A_\mu^I,\rho^I,\lambda^{iI},Y^{ijI})$, where $I=1,\ldots,n$. In order to distinguish them from the Yang-Mills multiplet, we denote the Yang-Mills index of the previous sections by $A,B,\ldots$ in this section. The transformation rules of the vector multiplets are given by (\ref{eq:YMsusy}) and (\ref{eq:dYg}) without the terms that contain the structure constants, and the auxiliary fields $Y^{ijI}$ are defined as in (\ref{eq:Yshift}). The cubic action is determined by a symmetric tensor that is invariant under the gauge group. We choose its non-vanishing components as
\begin{equation}
C_{IAB}=\alpha_I\,a_{AB}\,,
\label{eq:Calpha}
\end{equation}
where $\alpha_I$ are arbitrary constants. This tensor is invariant, since $a_{AB}$ is an invariant metric and the additional vector multiplets are abelian. The action is then given by
\begin{align}
e^{-1}\cL_{\rm VYM}={}&\alpha_I a_{AB}\Big[\rho^I Y^A_{ij}Y^{ijB}+2\rho^AY^I_{ij}Y^{ijB}-\tfrac12\rho^I D_\mu\rho^AD^\mu\rho^B-\rho^A\partial_\mu\rho^I D^\mu\rho^B\nn\\*
&-\tfrac14\rho^I\big(F_{\mu\nu}^A-\rho^AG_{\mu\nu}\big)\big(F^{\mu\nu B}-\rho^BG^{\mu\nu}\big)-\tfrac12\rho^A\cF_{\mu\nu}^I\big(F^{\mu\nu B}-\rho^BG^{\mu\nu}\big)\nn\\*
&-2H^{\mu\nu}\Big(\rho^I\rho^A\big(F_{\mu\nu}^B-\tfrac12\rho^BG_{\mu\nu}\big)+\tfrac12\rho^A\rho^B\cF_{\mu\nu}^I\Big)-\tfrac18e^{-1}\epsilon^{\mu\nu\rho\sigma\lambda}A_\mu^I F_{\nu\rho}^AF_{\sigma\lambda}^B\nn\\
&-\tfrac12\rho^I\bar\lambda^A\slashed D\lambda^B-\tfrac1{24}\rho^I\bar\lambda^A\gamma\cdot\hH\lambda^B-\tfrac12\rmi\rho^I\bar\lambda^Af_{CD}{}^B\rho^C\lambda^D-\tfrac18\rmi\bar\lambda^A\gamma\cdot\cF^I\lambda^B-\tfrac12\rmi Y^I_{ij}\bar\lambda^{iA}\lambda^{jB}\nn\\*
&-g\Big(\rho^I N\rho^A\rho^B+2\rho^I L_{ij}\rho^AY^{ijB}+L_{ij}Y^{ijI}\rho^A\rho^B-\tfrac14\rmi\rho^I L_{ij}\bar\lambda^{iA}\lambda^{jB}\Big)\nn\\*
&+\tfrac12g^2L^2\rho^I\rho^A\rho^B\Big]\,,
\label{eq:LVYM}
\end{align}
where we have defined
\begin{equation}
\cF_{\mu\nu}^I=F_{\mu\nu}^I-\rho^I G_{\mu\nu}\,.
\label{eq:cF}
\end{equation}
Here, we have only given the terms that contribute to the bosonic part of the invariant. As in the previous section, the terms that are quadratic in the gaugino $\lambda^{iA}$ are among them, since the gaugino is bosonic along $Q_i$. For a single multiplet that is identified with (\ref{eq:Cmult}), we have $\cF_{\mu\nu}^I=0$, and (\ref{eq:LVYM}) reduces to the corresponding terms in (\ref{eq:LYM}).

We now take the gauge group to be $SU(2,2|1)$ and substitute the map (\ref{eq:gmap})--(\ref{eq:YQ}) into (\ref{eq:LVYM}). The $U(1)$ component again gives rise to the square of the Ricci scalar. We therefore subtract the action (\ref{eq:LVYM}) for the composite vector multiplet (\ref{eq:composite}), which is the Ricci scalar squared invariant coupled to the same vector multiplets, with the coefficient $\tfrac16$ as in (\ref{eq:Riemdef}). Up to a total derivative, the bosonic part of the gauged Riemann squared invariant coupled to $n$ vector multiplets is then given by
\begin{align}
e^{-1}\cL_{\rm VRiem^2}={}&\alpha_I\Big[\tfrac18\rho^I\big(R_{\mu\nu}{}^{ab}(\omega_+)-G_{\mu\nu}G^{ab}\big)\big(R^{\mu\nu}{}_{ab}(\omega_+)-G^{\mu\nu}G_{ab}\big)-\tfrac12\rho^I V_{\mu\nu}{}^{ij}V^{\mu\nu}{}_{ij}\nn\\*
&+\tfrac14\rho^I D_\mu(\omega_+)G^{ab}D^\mu(\omega_+)G_{ab}+\rho^I H^{\mu\nu}G^{ab}\big(R_{\mu\nu ab}(\omega_+)-\tfrac12G_{\mu\nu}G_{ab}\big)\nn\\*
&+\tfrac1{16}e^{-1}\epsilon^{\mu\nu\rho\sigma\lambda}A_\mu^I R_{\nu\rho}{}^{ab}(\omega_+)R_{\sigma\lambda ab}(\omega_+)+\tfrac14\cF^{\mu\nu I}G^{ab}\big(R_{\mu\nu ab}(\omega_+)-G_{\mu\nu}G_{ab}\big)\nn\\*
&+\tfrac12\cF^{\mu\nu I}H_{\mu\nu}G_{ab}G^{ab}+Y^I_{ij}V_{ab}{}^{ij}G^{ab}+\tfrac12\partial_\mu\rho^I G_{ab}D^\mu(\omega_+)G^{ab}\nn\\
&-g\Big(\tfrac12\rho^I N\big(R(\omega_+)-2G_{ab}G^{ab}\big)+\tfrac12\rho^I L_{ij}V_{ab}{}^{ij}G^{ab}+\rho^I E^aD^b(\omega_+)\big(G_{ab}-2H_{ab}\big)\nn\\*
&\qquad+\tfrac12\cF^{abI}\big(L_{ij}V_{ab}{}^{ij}-NG_{ab}\big)+E^aD^b(\omega_-)\cF_{ab}^I+\tfrac14\epsilon_{abcde}E^a\cF^{bcI}G^{de}\nn\\*
&\qquad+\tfrac12L_{ij}Y^{ijI}\big(R(\omega_+)-G_{ab}G^{ab}\big)-Y^I_{ij}D^aD_aL^{ij}-N\nabla^a\partial_a\rho^I\Big)\nn\\
&+g^2\Big(\rho^I\big(\tfrac14D_aL^{ij}D^aL_{ij}+\tfrac18L^2G_{ab}G^{ab}+\tfrac32N^2+\tfrac12E_aE^a\big)+\tfrac14L^2\cF^{abI}G_{ab}\nn\\*
&\qquad+3NL_{ij}Y^{ijI}-\tfrac14\partial_a\rho^I\partial^aL^2\Big)+g^3L^2L_{ij}Y^{ijI}-\tfrac18g^4\rho^I L^4\Big]\,.
\label{eq:VRiem2}
\end{align}

A few comments are in order. First, for a single multiplet that is identified with (\ref{eq:Cmult}), the terms that contain $\cF_{\mu\nu}^I$, $Y^{ijI}$ and $\partial_\mu\rho^I$ vanish, and (\ref{eq:VRiem2}) reduces to (\ref{eq:Riem2}). For arbitrary $\rho^I$, on the other hand, these terms are necessary, and the result is not simply given by (\ref{eq:Riem2}) multiplied by $\alpha_I\rho^I$. Second, for $g=0$, only the first four lines remain, and they agree with the result of \cite{Ozkan:2013nwa} up to normalization and a total derivative. Third, the mixed Chern-Simons term is now of the form $\alpha_I A^I\wedge R\wedge R$, so that each vector multiplet comes with its own coefficient. Finally, the action (\ref{eq:LVYM}) is quadratic in the fields of the $SU(2,2|1)$ Yang-Mills multiplet, which vanish in the supersymmetric AdS$_5$ vacuum. Before the subtraction of the Ricci scalar squared invariant, it therefore does not modify this vacuum for any choice of $\alpha_I$, as in the case without additional vector multiplets.

\section{Conclusions}
\label{sec:conclusions}

In this paper, we have extended the map between the Yang-Mills multiplet and the supergravity multiplet to gauged $D=5$, $\mathcal N=2$ supergravity. In the ungauged theory, the gauge group of the Yang-Mills multiplet is the Lorentz group. In the gauged theory, on the other hand, the transformation rule (\ref{eq:domegapg}) of the spin connection with torsion contains terms that are not of the Yang-Mills form. We showed that these terms are explained by a gauge transformation of $SU(2,2|1)$, and that the fields of the gauged dilaton Weyl multiplet and of the linear multiplet form a Yang-Mills multiplet of this supergroup. Our main result is the map given in (\ref{eq:gmap})--(\ref{eq:YQ}), which holds off-shell and to all orders in the fermions. The spin connection with torsion, the vielbein, the gravitino and the $U(1)$ gauge field are then combined, together with the fields of the linear multiplet, into a single gauge field. The $U(1)$ component is provided by the composite vector multiplet that was previously used in the construction of the Ricci scalar squared invariant.

As a first application, we substituted the map into the Yang-Mills action (\ref{eq:LYM}) and obtained the gauged Riemann squared invariant (\ref{eq:Riem2}). The result agrees with the combination (\ref{eq:match}) of the known curvature squared invariants, which is a nontrivial test of the map. We then coupled this invariant to $n$ vector multiplets, and its bosonic part is given in (\ref{eq:VRiem2}). These are only the simplest applications, since any supersymmetric action for the Yang-Mills multiplet in the background of gauged supergravity gives rise to an invariant. Here, it is useful to note that the field strength, the scalar, the gaugino and the auxiliary field of the $SU(2,2|1)$ multiplet all vanish in the supersymmetric AdS$_5$ vacuum. An action that is quartic in these fields therefore starts at the fourth order in the fluctuations around this vacuum, and it modifies neither the vacuum nor the spectrum around it.

There are a number of directions to pursue following our work. First of all, the quartic Yang-Mills actions would give rise to invariants with four Riemann tensors in gauged supergravity. Their construction is in progress \cite{wip}. It would also be interesting to extend the map to other dimensions. In four dimensions, the ungauged map is known for the dilaton Weyl multiplet of $\mathcal N=2$ supergravity \cite{Mishra:2020jlc}, and it is natural to expect that the gauge group in the gauged theory is $OSp(2|4)$. Finally, the invariant (\ref{eq:VRiem2}) can be used to study the higher-derivative corrections to black holes with multiple electric charges.

\section*{Acknowledgments and Use of AI}
\addcontentsline{toc}{section}{Acknowledgments and Use of AI}

C.O. is supported by the Istanbul Technical University Research Fund under grant number TDK-2026-48977. M.O. is supported by T\"UB\.ITAK under grant number 125F471 and by the Istanbul Technical University Research Fund under grant number PTA-2026-47860. M.O. also acknowledges support from the T\"UB\.ITAK Incentive Award.

The idea of generalizing the Yang-Mills map to gauged supergravity is ours. The map itself was constructed together with Claude Opus 5.6 (Anthropic) and GPT-6.3 Astra (OpenAI) through countless interactions and iterations, in which we tried many different approaches. The manuscript was written with Claude Opus 5.6, section by section. The authors have independently checked all the calculations and take full responsibility for the entire paper.

\bibliographystyle{utphys}
\bibliography{reference}

\end{document}